\documentclass[aps,pre,preprint,superscriptaddress]{revtex4-2} 

\usepackage{graphicx}
\usepackage{amsmath}
\usepackage{amssymb}
\usepackage{enumitem}
\begin{document}


\title{Analyzing Complex Networks with Quantum Walks}




\author{Jules Vandendriessche}
\affiliation{Department of Physics and Astronomy,
Ghent University,
9000 Ghent, Belgium}

\author{Jan Ryckebusch}
\affiliation{Department of Physics and Astronomy,
Ghent University,
9000 Ghent, Belgium}

\author{Luis E. C. Rocha}
\affiliation{Department of Economics,
Ghent University,
9000 Ghent, Belgium}
\affiliation{Department of Physics and Astronomy,
Ghent University,
9000 Ghent, Belgium}


\date{\today}

\begin{abstract}
The last couple of decades have seen the arrival of quantum walks to infer network properties. Although classical random walks have shown their potential, it remains unclear how quantum walks capture network structure beyond classical random walks. Continuous time and coined discrete time quantum walks introduce additional choices of evolution operators, coins, and initial conditions whose effects are not fully understood. We systematically compare classical and quantum walks on complex networks with varying degree and clustering heterogeneity, focusing on their long-time mean probability distributions. In contrast to classical random walks, whose stationary distributions are determined by node degrees, the unitary evolution of quantum walks makes their distributions depend on the full spectral structure of the evolution operator. We find that spectral localization and initial conditions strongly influence these distributions. Grover walks with single-edge initial conditions exhibit pronounced localization associated with spectral degeneracies, whereas Fourier- and Haar-random-coin walks generally show weaker localization. We connect spectral localization to average return probabilities and derive lower bounds on the source-averaged inverse participation ratio of the long-time probability distribution. Finally, we show that discrete-time quantum walks with Haar-random coins reveal community structure similarly to Fourier-coin walks, while averaging over random coin realizations removes their dependence on node labeling.
\end{abstract}


\maketitle

\section{Introduction}
\label{introduction}


Network models can be used to represent social, economic, technological, biological, and other systems~\citep{ biamonte_2019, costa_2011, newman_2018}. Most often, these networks show highly complex structures on different scales. The classical random walk (CRW) is a time-honored search algorithm whose diffusive properties have enabled one to extract features about the network, for example in node-ranking~\citep{brin_1998, carletti_2020, rocha_2014}, community detection~\citep{fortunato_2010, pons_2006, rosvall_2008} and link prediction~\citep{backstrom_2011, grover_2016, liu_2010, martinez_2016}.

The quantum walk (QW) is a quantum analog of the CRW. The state of a QW is described by a complex wavefunction subject to interference effects, which are absent in CRWs. For example, QWs diffuse ballistically ($\Delta x \sim t$) on one-dimensional structures~\citep{Aharonov_2001} and traverse a glued tree exponentially faster than CRWs~\citep{childs_2003}. Research exploring the potential of QWs extracting features of symmetric topologies is rich and ongoing~\citep{razzoli_2020, venancio_2023}, particularly to study localization~\citep{Inui_2004, Tregenna_2003, yin_2008}, entanglement~\citep{carneiro_2005, omar_2006} and topological phases~\citep{kitagawa_2010}.

Some of the aforementioned features of QWs are a consequence of the symmetries of the topological structure on which the diffusive QW occurs~\citep{rossi_2013}. For example, the lack of symmetry softens the impact of quantum interference and thereby slows down the propagation~\citep{duda_2023}. This highlights that the propagation of QWs is sensitive to the disordered topologies commonly found in complex networks.

Two widely studied classes of QWs are the continuous time quantum walk (CTQW)~\citep{childs_2003, farhi_1998} and the coined discrete time quantum walk (DTQW)~\citep{Aharonov_2001, shenvi_2003}. 
Compared to the simplicity of the CRW algorithm, QWs have much greater flexibility in their choices of evolution operators and initial conditions. For a CTQW, various Hamiltonians have been used in the evolution operator $\text{exp}(-iHt)$, such as the adjacency matrix~\citep{chen_2024, izaac_2017} and the (normalized) Laplacian of the network~\citep{lucas_2021,faccin_2013,goldsmith_2023}. The evolution operator of the DTQW has freedom in its selection of coins. 

A well known property of the CRW is that its limiting probability distribution (encoding the probability distribution of finding the walker at each node at infinite time) converges to the unique eigenvector that is proportional to the network's degree vector. Hence, the limiting distribution is uniquely determined by the degrees and not by other network properties. On the other hand, QWs evolve unitarily, which implies that the long-time mean probability distribution is a reflection of the full spectral structure of the evolution operator, and that QWs interact with network features beyond degree distributions. For CTQWs, localization has been linked to spectral degeneracies~\citep{ mulken_2007, bueno_2020} as well as network clustering~\cite{bottcher_2025}. The connection between DTQW and the network structure is more involved, impeding a spectral map between the DTQW evolution operator and the network's topology~\citep{zhan_2018}. As such, systematic studies of the long-time mean probability distribution of DTQW-based search algorithms remain largely unexplored for the disordered topologies typically found in networks. In particular, a study is in order of how sensitive those distributions are to choices in coins and initial conditions. 

In the context of network analysis, QWs have been actively explored as alternatives to CRWs in applications such as node ranking~\citep{lucas_2021, paparo_2013, park_2026}, community detection~\citep{faccin_2014, mukai_2020}, and link prediction~\citep{goldsmith_2023, moutinho_2023, qian_2017}. As QWs are sensitive to network features beyond the degree distribution, they may reveal structural information not encoded in the stationary distribution of the CRW. Nonetheless, in many applications, the choice of QW formulation warrants further justification, while a systematic analysis is often needed to clarify how its specific properties contribute to the observed results. Consequently, it remains difficult to determine whether results should be attributed to general QW properties, such as unitary evolution and interference, from the chosen evolution operator, or simply as an artifact of the network's structural properties. 

In this paper, we investigate CTQWs and DTQWs within a unified framework. The major contributions are the following: (1) We derive lower bounds connecting spectral localization to source-averaged localization of the long-time mean probability distribution. (2) We systematically compare CRW, CTQW, and DTQWs across network ensembles with varying levels of degree heterogeneity and network clustering. (3) We demonstrate that Haar-random coins can reveal community structure similarly to Fourier coins, while averaging over random coin realizations removes the dependence on node labeling in the ensemble limit.

\section{Classical and Quantum Walks on Networks}
\label{Classical and Quantum Walks on Networks}

 In Section \ref{Networks}, we introduce our conventions with regard to the used synthetic networks. The CRW is defined in Section \ref{Classical random walks}. The CTQW and DTQW are introduced in Sections~\ref{Continuous Time Quantum Walk} and ~\ref{Discrete Time Quantum Walk}. The initial conditions used are discussed in Section~\ref{Initial conditions}.
 
\subsection{Networks}
\label{Networks}

A network $G(V, E)$ is defined by a set of nodes $i \in V \subset \mathbb{N}$ and edges $(i,j)\in E \subset \mathbb{N}^2$. The number of nodes and edges is $N =|V|$ and $m =|E|$ respectively. Throughout this paper, we consider undirected and connected networks, whereby every node can reach every other node in a finite number of steps. An undirected and unweighted network is uniquely determined by its adjacency matrix $A$. The elements of the adjacency matrix are 

\begin{equation}
A_{ij} =
\left\{
\begin{array}{ll}
1 ~ \text{for} ~(i,j) \in E, ~ 1 \le i,j \le N\\
0 ~ \text{for} ~ (i,j) \notin E,~ 1 \le i,j \le N.
\end{array}
\right.
\end{equation}

The degree of a node $i$ is $d_i = \sum_{j = 1}^{N}A_{ij}$. A directed edge set is defined as $ E' = \{(i,j),(j,i)| (i,j) \in E\}$. Nodes in complex networks may cluster, thereby creating local structures. A well-known measure for the degree of clustering is the average clustering coefficient 

\begin{equation}
\label{clustering}
 \overline{C} = \frac{1}{N} \sum_{i=1}^{N} \Big( \frac{ 1}{d_i(d_i-1)} \sum_{j,k=1}^{N} A_{ij}A_{jk} A_{ki} \Big).
\end{equation}
The average clustering coefficient $ 0 \leq \overline{C} \leq 1$ quantifies the average tendency of two nodes that share a common neighbor to form a triangle.

\begin{figure}
 \centering 
 \includegraphics[width=0.8\columnwidth, angle=0]{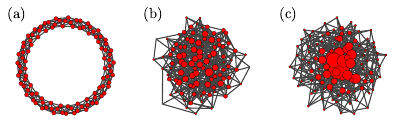} 
 \caption{Classes of synthetic networks used in this work. (a) WS before being rewired. (b) ER network. (c) BA network. These networks have $\langle d \rangle \approx 8$ and $N = 100$. The size of the node corresponds to the degree. } 
 \label{graph_examples}%
\end{figure}

Synthetic network models can generate diverse structures. The Erdős–Rényi model (ER)~\citep{Erdos_1984} connects nodes randomly with a probability $p$, generating models with a homogeneous degree distributions and low clustering. The Barabasi-Albert model (BA)~\citep{Barabasi_1999} makes edges through preferential attachment. This creates networks with a heterogeneous degree distribution and low clustering. The Watts–Strogatz model (WS)~\citep{Watts_1998}, starts from a symmetric network with high clustering and rewires edges with probability $q$. This creates networks with high clustering and small diameters. Figure~\ref{graph_examples} shows an example for each of these networks.

\subsection{Classical random walks}
\label{Classical random walks}
The state vector $P_i(t)$ of the CRW encodes the probability of finding the walker in node $i$ at time $t$. The $N \times 1$ column matrix $| P(t) \rangle$ represents the probabilities $P_i(t)$ for nodes $i \in [1, 2, \dots, N]$

\begin{equation}
|P(t) \rangle \equiv
\begin{pmatrix}
P_1(t) \\
P_2(t) \\
\vdots \\
P_N(t)
\end{pmatrix}.
\label{eq:probability_vector}
\end{equation}
The basis state $|i \rangle$ is associated with node $i$, and the set ${|i\rangle}$ is orthonormal. For the discrete time version of the CRW, the state vector is evolved according to
\begin{equation}
|P(t+1) \rangle = M |P(t) \rangle.
\label{CRW}
\end{equation}

\noindent In this expression, one defines the stochastic matrix $M = AD^{-1}$, with the diagonal matrix $D_{ij} = \delta_{ij} d_i$. For a connected and aperiodic $G(V, E)$, $M$ has an eigenpair ($\lambda_r, ~ | \pi_r \rangle$) with a unique leading eigenvalue $\lambda_r$ \citep{perron_1907}. As a result, the CRW’s limiting distribution converges to the corresponding eigenvector $|\pi_r \rangle$

\begin{equation}
\lim_{t \rightarrow \infty} | P(t) \rangle = \lim_{t \rightarrow \infty} M^t |P(0) \rangle \equiv |{\pi_r} \rangle.
\end{equation}
It can be shown that the leading eigenvector $| \pi_r \rangle$ is the $N \times 1 $ normalized node degree vector

\begin{equation}
|{\pi_r}\rangle = \frac{|d\rangle}{\sum_{i = 1}^N d_i},
\end{equation}

with $\langle i | d\rangle = d_i$. 

The continuous time CRW evolves according to 

\begin{equation}
|P(t)\rangle = e^{-tH_r}|P(0)\rangle.
\end{equation}

\noindent Here, $H_r = LD^{-1}$ is the infinitesimal stochastic operator and $L = (D-A)$ the combinatorial graph Laplacian \citep{bottcher_2024}. For a connected network, there is the unique eigenpair of $H_r$ which gives the limiting distribution that is equal to the one obtained with the discrete CRW. Note that the limiting distribution $\lim_{t \to \infty} | P(t) \rangle$ of the CRW is independent of the choices made with regard to the initial condition $| P(t = 0) \rangle$.

A topic of discussion in this paper is the localization of probability across network nodes. Localization is measured through the inverse participation ratio (IPR), which is defined as

\begin{equation}
\label{IPR}
\text{IPR}(\pi) = \sum_{i = 1} ^{N} \langle i |\pi \rangle^2,
\end{equation}

\noindent with $\pi$ a normalized distribution $\sum_{i}^N \langle i|\pi \rangle = 1$. For complete localization, one has $\langle i|\pi\rangle = \delta_{ij}$ and $\text{IPR} = 1$. A uniform distribution over the $N$ nodes results in $\text{IPR} = 1/N$. The $1/N \leq \text{IPR} \leq 1$ is a measure of the number of nodes over which the distribution is spread. Since $\langle i|\pi_r \rangle \sim d_i$, the CRW preferentially localizes on high-degree nodes, and $\text{IPR}(\pi_r)$ reflects the degree heterogeneity of the networks.

\subsection{Continuous time quantum walk (CTQW)}
\label{Continuous Time Quantum Walk}
The state of the QW at a given time is determined by the wavefunction $|\psi(t) \rangle$. In the CTQW, the temporal evolution of the walker on the network is governed by the Schrödinger equation
\begin{equation}
\frac{d }{ d t} | \psi(t) \rangle = -i H | \psi(t) \rangle,
\end{equation}

\noindent with $i = \sqrt{-1}$ and $H$ the Hamiltonian. The Hilbert space of the CTQW is spanned by $\mathbb{C}^N$, and at each instant of time a complex number is associated to each node. The probability of finding the walker at node $i$ at time $t$ is given by the Born rule

\begin{equation}
P_i(t) = |\langle i | \psi(t)\rangle|^2.
\end{equation}

Unlike classical walks, quantum walks evolve unitarily and hence do not converge to a limiting distribution \footnote{This can be understood from unitary evolution being time reversible. Convergence after evolution implies a process that is not time reversible.}. In those situations, one can resort to time-averaged distributions $| \pi_c \rangle$, for which the $i$-th entry is defined as 

\begin{equation}
\langle i|\pi_c \rangle \equiv \lim_{T \to
\infty}\frac{1}{T} \int_{0}^{T}|\langle i|e^{-iHt}| \psi(0)\rangle|^2 \text{d}t.
\end{equation}

\noindent Henceforth, we refer to $|\pi_c \rangle$ as the limiting distribution. It can be computed with the aid of the spectral decomposition of $H$. The eigenpairs are denoted as $(\lambda_k$, $|\lambda_k, a \rangle)$, where $k \in \{ 1,2, \dots, N_k\}$ labels the distinct eigenvalues, $g_k$ denotes the degeneracy of $\lambda_k$ and $a \in \{1,2,\ldots,g_k \}$. The eigenprojector of $\lambda_k$ is 
\begin{equation}
\label{eigenprojector}
\Pi_k = \sum_{a = 1}^{g_k} |\lambda_k,a\rangle \langle \lambda_k,a|.
\end{equation}
Without loss of generality, we can assume orthonormal eigenvectors, i.e. $ \langle \lambda_k,a|\lambda_{k’},a’\rangle = \delta_{k,k’} \delta_{a,a’}$ (which can always be obtained after Gram-Schmidt orthonormalization). The limiting distribution of the CTQW is given by~\citep{portugal_2013}

\begin{equation}
\langle i|\pi_c \rangle = \sum_{k = 1}^{N_\lambda} \langle i | \Pi_k \rho(0) \Pi_k|i \rangle,
\label{ld_c}
\end{equation}
with $\rho(0) = |\psi(0) \rangle \langle\psi(0)|$ the initial condition density matrix. In line with Ref.~\cite{faccin_2013}, we put forward the symmetric and normalized Laplacian of the network as Hamiltonian

\begin{equation}
H_q = D^{-1/2} L D ^{-1/2}.
\end{equation}
The Hermitian operator $H_q$ is related to $H_r$ by means of the similarity transformation $H_q = D^{-1/2} H_r D^{1/2}$. Accordingly $H_q$ and $H_r$ share the same eigenvalues, and eigenvectors that are related by $D^{-1/2}$. In particular, the eigenvectors corresponding to the unique lowest eigenvalue $\lambda_0 = 0$ are $|\pi_r \rangle \sim D |\mathbf{1} \rangle$ and $|\lambda_0 \rangle \sim D^{1/2} |\mathbf{1} \rangle$ for the classical and quantum walk, respectively, with $ | \mathbf {1} \rangle$ the one vector. Faccin et al.~\cite{faccin_2013} used this observation to write the limiting distribution of the quantum walk $| \pi_c \rangle$ as a sum of the classical term $| \pi_r \rangle $ and the quantum correction term $ | \tilde{\pi}_c \rangle$

\begin{equation}
\label{quantumness CTQW}
|\pi_c \rangle = (1-\epsilon)|\pi_r\rangle + \epsilon|\tilde{\pi}_c\rangle,
\end{equation}

where
\begin{equation}
\epsilon = 1 - \langle \lambda_0 | \rho(0) | \lambda_0 \rangle.
\end{equation}
The first term in Eq.~(\ref{quantumness CTQW}) measures the projection of the QW's limiting distribution on the CRW's one, whereas the quantumness $\epsilon$ measures the relative weight of the quantum correction term. For a walker that is initially distributed uniformly across the $N$ nodes $ |\psi(0) \rangle = |1 \rangle / \sqrt{N}$, the quantumness is given by

\begin{equation}
\label{quantumness_CTQW}
\epsilon = 1 - \frac{\langle \sqrt{d}\rangle^2}{\langle d\rangle}.
\end{equation}
Hereby, the numerator corresponds to the variance of the square root of the degree~\citep{faccin_2013}. For networks with a homogeneous degree distribution, the limiting distribution of the CTQW starting from a uniform state is dominated by the classical term. On graphs with a heterogeneous degree distribution, the quantum correction increases in relevance.


Spectral localization of the evolution operator is directly related to the limiting distributions of CTQWs~\citep{mulken_2007}. We define the spectral localization $(\text{SL})$ of the CTQW as

\begin{equation}
\label{SL ctqw}
\text{SLc} = \frac{1}{N} \sum_{i = 1}^{N}\sum_{k = 1}^{N_\lambda} |\langle i | \Pi_k|i
\rangle|^2,
\end{equation}
with $\Pi_k$ as defined in Eq.~(\ref{eigenprojector}). For a non-degenerate eigenspectrum, $\text{SLc}$ simplifies to $ \frac{1}{N}\sum_{k} \sum_{i = 1}^{N} |\langle i|\lambda_k\rangle|^4$, which is the mean $\text{IPR}$ of the eigenvectors. A lower bound for $\text{SLc}$ is obtained using Jensen's inequality $\text{SLc} \geq\frac{1}{N^2} \sum_{k = 1}^{N_\lambda} (\sum_{i = 1}^{N} \langle i | \Pi_k|i \rangle)^2$. Since the trace of an eigenprojector is equal to the number of degeneracies $g_k$ associated with the eigenvalue $\lambda_k$, one obtains $\text{SLc} \geq\frac{1}{N^2} \sum_k^{N\lambda} g_k^2$. Spectral localization is equal to the average return probability of the CTQW~\citep{mulken_2007}, which is the average probability of finding the walker back at the initial node. This is further explored in Section~\ref{Return Probabilities}.

\subsection{Discrete time quantum walk (DTQW)}
\label{Discrete Time Quantum Walk}
\subsubsection{\textbf{Algorithm}}
\label{Algorithm}

The DTQW was originally defined on the line~\citep{Aharonov_2001}, where the walker has an internal degree of freedom (a spin-$1/2$) corresponding to moving left or right. DTQWs on networks also possess internal degrees of freedom, corresponding to moving along one of the outgoing edges of the node at the current location. Each node $i$ is associated with a local Hilbert space $\mathcal{H}_i$ which is spanned by the outgoing edges ${|i \to j \rangle }$. The total Hilbert space is the direct sum $\mathcal{H} = \mathcal{H}_1 \oplus \mathcal{H}_2 \oplus \ldots \oplus \mathcal{H}_N$ and has dimension $2m$. At every $t$, a complex weight is associated with every directed edge $(i,j)$ in the network. The quantum state of the DTQW is defined in the directed edge space and is given by

\begin{equation}
| \psi(t) \rangle = \sum_{i=1}^{N} \sum_{j\in \Gamma_i}\psi_{(i,j)}(t) |i \rightarrow j \rangle,
\end{equation}

\noindent with $\Gamma_i = \{j|A_{ij} =1\}$, the set of neighbors of node $i$, and $\psi_{(i,j)}(t) = \langle i \to j | \psi(t) \rangle$. As the walker explores the network's edges, summing over the outgoing ones of the node determines the probability of finding the walker at that node $i$ at time $t$

\begin{equation}
P_i (t) = \sum_{j \in \Gamma_i}| \psi_{(i,j)}(t) |^2.
\end{equation}

The evolution of the quantum state is governed by a unitary operator $U$, which is applied at integer times

\begin{equation}
| \psi(t) \rangle = U^{t} | \psi(0) \rangle , ~ t \in \mathbb{N}.
\end{equation}
We write matrix elements in the directed edge basis as $\langle i \to j | U | k \to l \rangle \equiv U_{(i,j), (k,l)}$. The evolution operator $U$ is the product of two operators 

\begin{equation}
U = SC.
\end{equation}
First, the coin operator,

\begin{equation}
C = \bigoplus _{i=1}^N C_i,
\end{equation}
with $C_i$ the node-dependent coins acting on $H_i$. The $C_i$ rotates the probability amplitudes $\psi_{(i,j)}$ of the outgoing edges $|i \to j \rangle $ of node $i$. Formally, unitarity is the sole requirement imposed on $C_i$. The second operator is the flip-flop operator $S$ acting on the directed edges

\begin{equation}
S |i \rightarrow j \rangle = |j \rightarrow i \rangle,
\end{equation}
which relates the Hilbert spaces $\mathcal{H}_i$ and $\mathcal{H}_j$ of connected nodes. The role of the flip-flop operator is to move the walker across the network. 
The limiting distribution $| \pi_d \rangle$ of the DTQW corresponding with node $i$ is given by~\citep{portugal_2013}

\begin{equation}
\langle i | \pi_d \rangle= \lim_{T \to \infty} \frac{1}{T} \sum_{t = 0}^{T-1}\sum_{j \in \Gamma_i} |\langle i \to j|U^t| \psi(0)\rangle|^2,
\end{equation}
where the average is taken over $T$ discrete times. Similar to CTQW (see Eq.~(\ref{ld_c})), $ | \pi_d \rangle$ is obtained by diagonalizing $U$ and determining the eigenpairs $(\lambda_{k}$, $|\lambda_k, a \rangle)$. Since the dimension of $U$ is $2m \times 2m$, there are $2m$ eigenpairs. We assume orthogonal eigenvectors $ \langle \lambda_k, a|\lambda_{k’}, a’ \rangle = \delta_{a,a’} \delta_{k,k’}$. The limiting distributions are obtained as

\begin{equation}
\label{ld_d}
\begin{split}
\langle i|\pi_d\rangle = \sum_{j \in \Gamma_i}\sum_{k=1}^{N_\lambda} \langle i \to j| \Pi_k \rho(0) \Pi_k | i \to j \rangle
\end{split}
\end{equation}

\begin{figure}
\centering
\includegraphics[width= 0.6\columnwidth, angle=0]{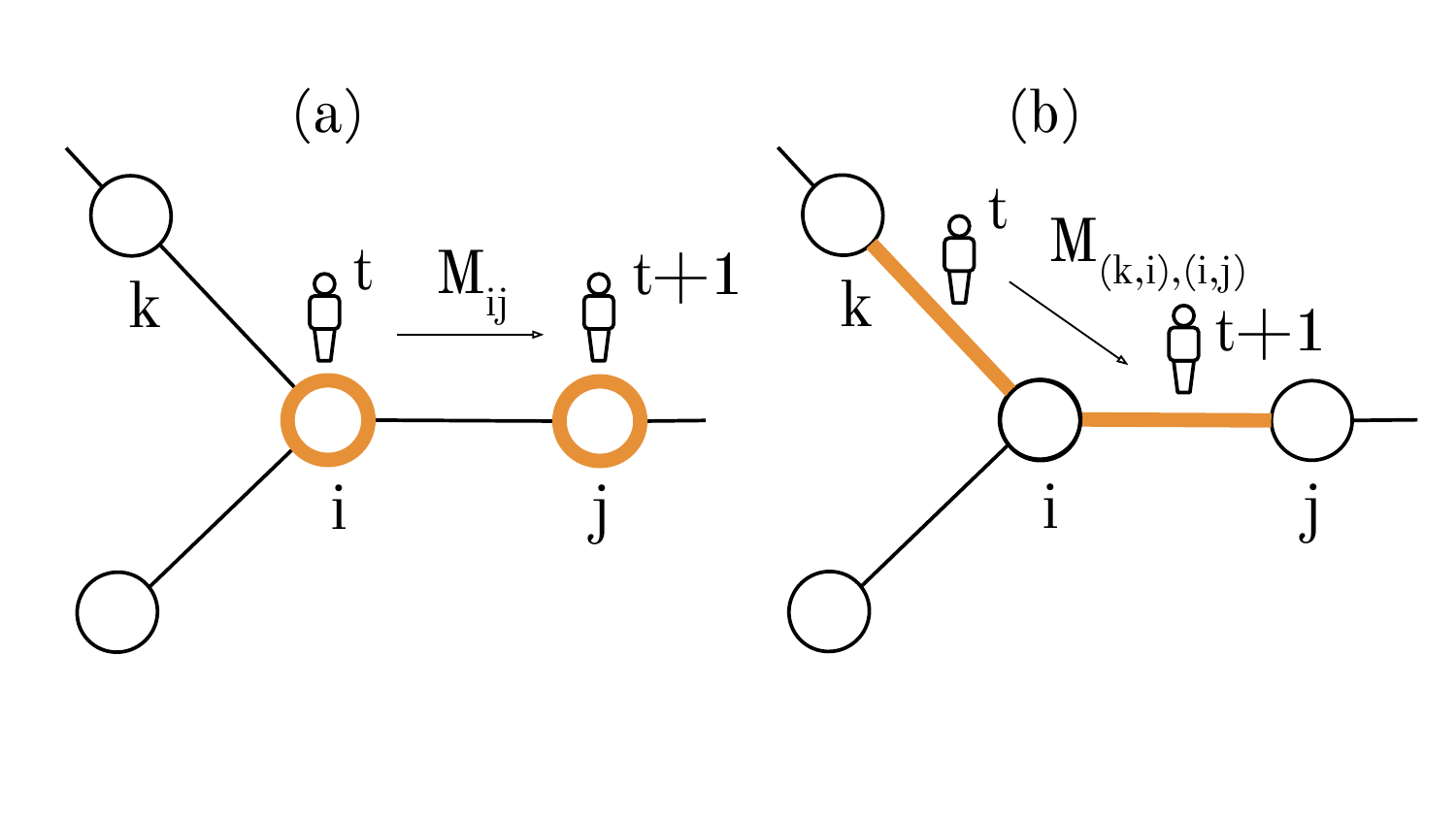} 
\caption{Schematic representation of a first- and second-order Markov process. (a) The matrix entry $M_{ij}$ encodes the probability of a walker in node $i$ going to node $j$ in a discrete timestep. (b) The second-order matrix entry $M_{(k,i),(i,j)}$ encodes the conditional probability of the walker’s $i \to j$ move right after the $k \to i$ one.}
\label{markov}%
\end{figure}

In line with the adopted methodology for the CTQW (Section~\ref{Continuous Time Quantum Walk}), $|\pi_d\rangle$ can be related to $|\pi_r \rangle$ provided that (i) the spectrum of $U$ is non-degenerate and (ii) the eigenvectors of $U$ are delocalized \cite{vyas_2026}. Under those conditions, the limiting distribution of a non-degenerate DTQW with $|\psi(0) \rangle = \sum_{(i,j) \in E’}\frac{1}{\sqrt{2m}}| i \to j \rangle$ can be written as \cite{vyas_2026}

\begin{align}
\langle i|\pi_d\rangle &= \langle i|\pi_r \rangle + \frac{1}{2m}
\sum_{j \in \Gamma_i}
\sum_{k=1}^{2m}
\Bigg(
|\langle i \to j | \lambda_k \rangle|^2
\notag \\
& \times \sum_{(r,s),(p,q)\in E'}
(1-\delta_{(r,s),(p,q)})
(\Pi_k)_{(r,s),(p,q)}
\Bigg).
\end{align}

\noindent The first term in the above expression is the probability of finding the walker at node $i$ at $t \to \infty$ according to the CRW (Section~\ref{Classical random walks}), while the second term can be seen as a quantum correction term. Assuming that $|\langle i \to j |\lambda_k\rangle|^2 \approx 1/2m$, i.e. delocalized eigenvectors, one has

\begin{align}
\label{pi_d_del}
\langle i|\pi_d\rangle &\approx \langle i | \pi_r \rangle + \frac{1}{(2m)^2} \sum_{j \in \Gamma_i} \Bigg( \sum_{k = 1}^{2m} \notag\\
& \sum_{(r,s), (p,q) \in E’} (1 - \delta_{(r,s), (p,q)}) (\Pi_k)_{(r,s),(p,q)} \Bigg),
\end{align}
where the sum in parentheses is zero because $\sum_{k = 1}^{2m} \Pi_k = I$. A similar proof is obtained starting from a localized state~\citep{vyas_2026}. Hence, the importance of the quantum correction to $ \langle i|\pi_d\rangle$ can be connected to the localization of the eigenvectors. One measure of this localization is the SL of the DTQW, which is defined analogously to Eq.~(\ref{SL ctqw}) as

\begin{equation}
\text{SLd} = \frac{1}{2m} \sum_{(i,j) \in E’} \sum_{k = 1}^{N_\lambda} |\langle i \to j | \Pi_k|i \to j
\rangle|^2.
\end{equation}

 \noindent Due to the enlarged state space, it has a lower bound $\text{SLd} \geq\frac{1}{4m^2} \sum_k^{N\lambda} g_k^2$. The $\text{SLd}$ quantifies the average probability of finding the walker at the edge, and not the node, from which it has been initialized. This is further explored in Section~\ref{Return Probabilities}.
\subsubsection{\textbf{Coins}}
\label{Coins}

The mathematical structure of the DTQW on a network is structurally similar to a second-order Markov process, with probability amplitudes replacing probabilities~\citep{Dimcovic_2011}. A second-order Markov process incorporates memory through the introduction of conditional transition probabilities $M_{(i,j), (j,k)}$ (see Fig.~\ref{markov}). It reduces to a first-order Markov process when the transition probability is independent of the previous step, i.e., $M_{(k,i),(i,l)} = \frac{M_{il}}{d_i} A_{ki}$. In the context of a DTQW, this means using $C_i$ with equal entries as node-specific coins, since $U_{(k,i),(i,l)} = C_{(k,i), (l,i)}$. That way, the transition probability amplitude associated to every directed edge would be independent of the walker's previous step, and the DTQW would be reduced to a first-order Markov process. However, this coin is not unitary and is excluded. At least one of the edges possesses a distinct probability amplitude, and the DTQW cannot be reduced to a first-order Markov process. A distinction could be made between the incoming edge and all other edges such that $\psi_{(i,j)}(t+1) = \left( U |\psi (t)\rangle \right)_{(i,j)} = S (\alpha \psi_{(j,i)} |j \to i \rangle + \beta \sum_{k \neq j ; A_{ki} = 1} \psi_{(k,i)} |k \to i \rangle)$, with $\alpha$ and $\beta$ entries of $C_i$. By requiring unitary, one retrieves the Grover version of the $d_i \times d_i$ coin for node $i$
\begin{equation}
\label{grover coin}
C_i^G = \frac{1}{d_i}
\left(
\begin{array}{cccc}
2-d_i & 2 &\cdots & 2 \\
2 & 2-d_i &\cdots & 2 \\
\vdots & \vdots & \ddots & \vdots \\
2 & 2 &\cdots & 2 - d_i \\
\end{array}
\right).
\end{equation}

\begin{figure}
\centering
\includegraphics[width=0.5\columnwidth, angle=0]{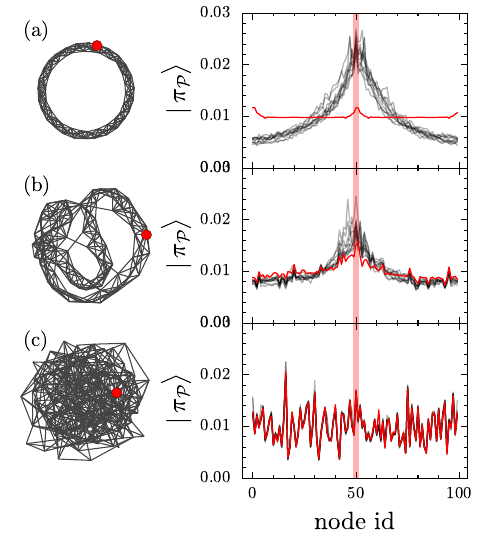} 
\caption{Impact of node-relabeling for a DTQW with a Fourier coin as quantified by the limiting distributions $| \pi_\mathcal{P} \rangle$.  The node id is the original node labeling of the network. Alternative node labelings are obtained by sampling a permutation matrix $\mathcal{P}$ and transforming the adjacency matrix $A$ as $A’ = \mathcal{P}^TA\mathcal{P}$. Limiting distributions $|\pi’\rangle$ obtained from $A’$ are mapped back to the original node id via $|\pi_{\mathcal{P}}\rangle = \mathcal{P}^{T}|\pi’ \rangle$. (a, b, c) Networks of the WS type with $N = 100$, $\langle d \rangle = 8$ and rewiring probabilities $q = 0$, $0.02$ and $1$ respectively. The source node is shown in red. The corresponding limiting distributions of the DTQWs are shown in the right panels as a function of the original node label. The limiting distribution with the identity permutation ($\mathcal{P} = I$) is shown in red, while the black curves correspond to limiting distributions obtained from randomly sampled permutation matrices. All initial conditions are of the search type (see Section~\ref{Initial conditions}).}
\label{nodelabeling}%
\end{figure}

\noindent The Grover coin is fully determined by the degree $d_i$ and has only real entries. It has been proven~\citep{higuchi_2014, mukai_2020} that the eigenvalues $\pm 1$ of the Grover walk on a non-bipartite graph are $b_1(G) \pm 1$ times degenerate, where $b_1(G) = m - N +1$ is the first Betti number of the network~\citep{horak_2009}. Another frequently used coin is the Fourier coin~\citep{bourgroura_2016, mukai_2020}

\begin{equation}
\label{fourier coin}
C_i^F = \frac{1}{\sqrt{d_i}}
\left(
\begin{array}{cccc}
1 & 1 &\cdots & 1 \\
1 & \omega & \cdots & \omega^{(d_i -1)} \\
\vdots & \vdots & \ddots & \vdots \\
1 & \omega^{(d_i -1)} & \cdots & \omega^{(d_i -1)(d_i -1)} \\
\end{array}
\right) ,
\end{equation}

\noindent with $\omega = e^{i 2\pi/d_i}$. It reduces to the Hadamard coin for $d_i = 2$ and puts equal strength $\frac{1}{\sqrt{d_i}}$ but different phases $\omega = e^{i 2\pi n /d_i}$ on all edges corresponding with a given node. It has the (undesirable) property that isomorphic networks can result in different DTQW behaviors~\citep{carneiro_2005}, implying that the node labeling impacts the walker's evolution. In Fig.~(\ref{nodelabeling}), we show the effect of node labeling for the Fourier coin using WS networks. These networks are generated from a regular network, whose construction provides a consistent node and edge labeling. A random permutation $\mathcal{P}$ is sampled, which relabels the nodes by transforming the adjacency matrix $A’ = \mathcal{P}^{T} A \mathcal{P}$. Limiting distributions $|\pi’\rangle$ are obtained using Eq.~(\ref{ld_d}) and are permuted to the original node labeling through $|\pi_{\mathcal{P}} \rangle = \mathcal{P}^{T}|\pi’\rangle$, where we add the subscript $\mathcal{P}$ to emphasize that $|\pi_{\mathcal{P}} \rangle$ is obtained using $A’$. For a QW that is invariant under node-relabeling, $|\pi_\mathcal{P} \rangle$ does not depend on $\mathcal{P}$. Limiting distributions subject to node-relabeling are shown in Fig.~\ref{nodelabeling}. The impact of node relabeling is most significant for highly symmetric networks, whereas increasing network rewiring progressively reduces the sensitivity towards the chosen node labeling. We address the issue of node labeling by randomizing the ordering of the nodes for all networks considered in this work.

In what follows, next to the Grover and Fourier coins of Eqs.~(\ref{grover coin}) and~(\ref{fourier coin}), we explore the potential of utilizing randomly sampled unitary matrices. These $d_i \times d_i$ matrices are generated according to the Haar measure~\citep{mezzadri_2006} and are referred to as Haar-random coins \citep{quillen_2026}. The matrices are sampled using the \texttt{scipy.stats.unitary\_group} function. For all nodes $i$, a random unitary matrix is independently sampled and used as the node specific coin $C_i$. These are generated at $t = 0$ and remain unaltered throughout the QW's evolution. The entries of these coins are statistically independent of the node labeling. The motivation for using random coins is that, while providing well-defined and unitary coins, \textit{on average} they do not introduce a bias towards any of the edges.

\subsection{Initial conditions}
\label{Initial conditions}

Equations~(\ref{ld_c}) and~(\ref{ld_d}) indicate that the initial state explicitly appears in the limiting degree distributions. To analyze this sensitivity, we consider three initial conditions for the DTQW. The \textit{single} version places a full amplitude on an edge from a selected source node $i$, i.e., $| \psi(0) \rangle = \sum_{(l,k) 
\in E'} \delta_{il}\delta_{jk} |l 
\to k \rangle $. The selection of a single edge might be undesirable in some applications. We therefore also consider the \textit{search} version, which distributes the probability amplitude equally among all outgoing edges of a single source node $i$, i.e. $|\psi(0) \rangle = \sum_{(l,k) \in E’}\frac{1}{\sqrt{d_i}} \delta_{il}|l \to k \rangle$. Both single and search lead to the probability distribution of finding the walker $P_k(0) = \delta_{ik}$. Nevertheless, the single and search versions make the walkers evolve differently on networks~\citep{Inui_2004, Tregenna_2003,Watabe_2008}. We also consider the \textit{uniform} initial condition, with $|\psi(0) \rangle = \sum_{i,j = 1}^{N} \frac{1}{\sqrt{d_iN}} A_{ij} |i \to j \rangle$. 

For the CTQW, we use the fully localized state $|\psi(0)\rangle = |i \rangle$, which serves as the analog of the the single initial condition of the DTQW. We consider the maximally delocalized state over the $N$ nodes $\langle i|\psi(0) \rangle = \frac{1}{\sqrt{N}}$. The different initial conditions and resulting initial probability distributions are summarized in Table \ref{initial_conditions_dtqw}. Hereafter, when discussing a QW paired with an initial condition, we use the notation ``(QW, initial condition)”.

\begin{table*}
\centering
\caption{Summary of the basic features of the DTQW, CTQW and CRW as search algorithm on a graph $G(V,E)$.}

\begin{tabular}{lccc}
\hline

& DTQW &CTQW & CRW \\

\hline

\textbf{Space} & $\mathbb{C}^{2m}$& $\mathbb{C}^N$ & $\mathbb{R}_+^N$\\

\hline

\textbf{Basis} & $\mathcal{H} = \oplus_{i=1}^{N} \{ |i \to j \rangle | A_{ij} =1\}$ & $\{|i \rangle| i \in V \}$ & $\{|i \rangle| i \in V \}$ \\

\hline

\textbf{Evolution operator} & $U = SC $ & $H_q = D^{-1/2}LD^{-1/2}$& $H_r = LD^{-1}$ \\
& $S |i \rightarrow j \rangle = |j \rightarrow i \rangle$ && \\
& C: coin && \\
& (Grover, Fourier, Haar-random)&& \\

\hline

\textbf{Initial condition} &&& \\

(a) Single & $ \psi_{(k,l)}(0) = \delta_{(k,l), (i,j)}$ & $\psi_k(0) = \delta_{ki}$ & $P_k(0)= \delta_{ki}$ \\

&for selected edge $(i,j)$&for selected node $i$&for selected node $i$\\

(b) Search & $\psi_{(k,l)}(0)=\frac{1}{\sqrt{d_i}} A_{il}\delta_{ik}$ & &\\

&for selected node $i$& & \\

(c) Uniform & $\psi_{(k,l)}(0)=\frac{1}{\sqrt{d_k N}} A_{kl}$ & $\psi_k(0) = \frac{1}{\sqrt{N}} $
& $P_k(0)= \frac{1}{N}$ \\

\hline

\textbf{Evolution} & $| \psi (t) \rangle = U^t |\psi(0) \rangle$ & $| \psi (t) \rangle = e^{-itH_q} |\psi(0) \rangle$& $P(t) = e^{-tH_r} P(0)$ \\

\hline

\textbf{Limiting distribution} &$\langle i | \pi_d \rangle = \lim\limits_{T \to \infty} \frac{1}{T} \sum_{t = 0}^{T-1}$
&$\langle i | \pi_c \rangle = \lim\limits_{T \to
\infty}\frac{1}{T} \int_{0}^{T}$& $\langle i |\pi_r \rangle = \frac{d_i}{\sum_{j= 1}^{N} d_j} $\\

&$\sum_{j \in \Gamma_i} |\langle i \to j|U^t| \psi(0)\rangle|^2$&$|\langle i|e^{-iH_qt}| \psi(0)\rangle|^2 \text{d}t$& \\

\hline
\end{tabular}

\label{initial_conditions_dtqw}
\end{table*}

\section{Statistical Properties of Walks on Networks}
\label{Statistical Properties of Walks on Networks}

In Section~\ref{Network ensemble}, we discuss the statistical properties of the network ensembles considered in this work. Examples of DTQW limiting distributions are presented in Section~\ref{Limiting Degree Distributions of DTQWs}. Section~\ref{Return Probabilities} examines the average tendency of the walks to return to their source node. In Section~\ref{Localization of the Limiting Distributions}, we investigate the localization properties of the limiting distributions.


\subsection{Network ensembles}
\label{Network ensemble}

We examine the spectral properties of the evolution operator and investigate whether they are correlated with structural features of the network, for various ensembles of networks. To obtain those, we adopt the following procedure

\begin{enumerate}[
 label=Step \arabic*.,
 leftmargin=*
]
 \item Create a BA or a WS network with $m$ edges.
 \item Randomly remove a fraction $ 0 \leq q \leq 1 $ of the $m$ edges.
 \item Randomly connect unconnected node pairs until the number of edges $m$ is restored.
 \item Check whether the resulting network is fully connected. If so, add it to the sample. If not, return to Step 1.
\end{enumerate}

\begin{figure}
 \centering 
 \includegraphics[width=0.8\textwidth, angle=0]{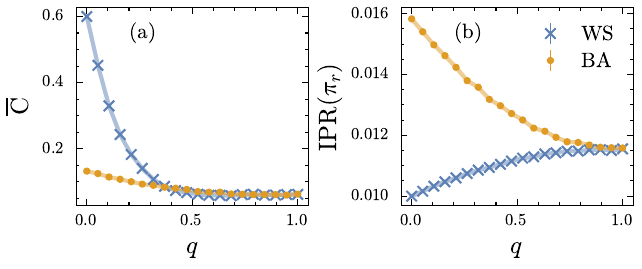} 
\caption{The rewiring probability dependence of the (a) average local clustering coefficient and (b) degree heterogeneity measured by $\text{IPR}(\pi_ r)$ (Eq.~(\ref{IPR})) for WS and BA networks.} 
 \label{graph_properties}%
\end{figure}

\noindent Under this procedure, the BA and WS networks gradually transform into ER ones. As motivated in Section~\ref{Coins}, nodes are labeled randomly. The above four-step procedure does not fully isolate clustering or degree heterogeneity. Instead, it evolves them simultaneously. Clustering is quantified by the average clustering coefficient $\overline{C}$ of Eq.~(\ref{clustering}) and degree heterogeneity by $\text{IPR}(\pi_r)$. As illustrated in Fig.~\ref{graph_properties}, the resulting network ensembles have properties that evolve with $q$. Accordingly, they can be used to study the behavior of QWs for varying degree of heterogeneity and clustering. Throughout this work, the displayed results are averaged over 100 network realizations from the rewiring procedure, with $N = 100$ and $\langle d \rangle \approx 8$.

\begin{figure}
 \centering 
 \includegraphics[width= 0.6\columnwidth, angle=0]{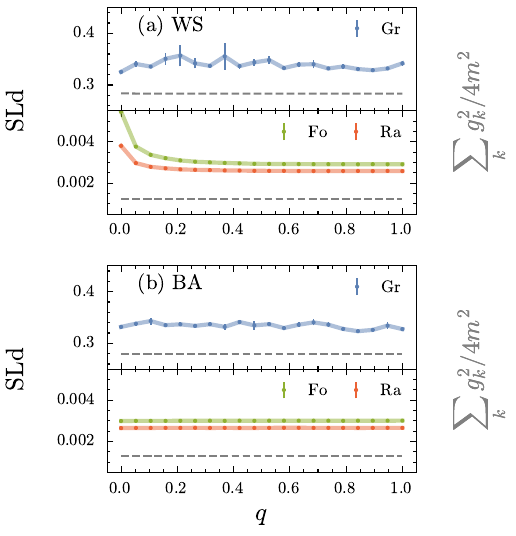} 
 \caption{Spectral properties of the evolution operator $U$ of DTQWs as a function of rewiring probability $q$ for several network ensembles. Results are shown for the Grover (Gr), Fourier (Fo), and Random (Ra) coins. Degeneracies provide a lower bound for the $\text{SL}$ (dashed gray line). As the $\text{SLd}$ of the Grover coin is nearly two orders of magnitude larger than for the Fourier/Haar-random coins, we display them in separate panels. (a) Rewired WS networks. (b) Rewired BA networks.} 
 \label{graph_properties2}%
\end{figure}

We evaluate the spectral decomposition of the evolution operators. Figure~\ref{graph_properties2} shows that the DTQW with the Grover coin has the expected strongly degenerate spectrum for all networks considered. The lower bound of $\text{SLd}$ can be approximated using the network's Betti number and assuming that the only degenerate eigenvalues are $\pm 1$, one has $\sum_k g_k^2/4m^2 \geq [(b_1(G) + 1)^2 + (b_1(G) - 1)^2 + 2N]/4m^2 \approx (m -N)^2/2m^2$. With the choices adopted in this work, we obtain $\text{SLd} > 9/32$. Both Fourier and Haar-random coins have $\sum_k g_k^2/4m^2 = 1/800$, which is the minimal value, as both coins have a non-degenerate spectrum for the considered networks. Henceforth, we refer to these DTQWs as non-degenerate DTQWs. Spectral localization of non-degenerate DTQWs for WS networks is impacted by rewiring the network, but not for BA networks. The steep drop in $\text{SLd}$ for non-degenerate DTQWs correlates strongly with $\overline{C}$. As becomes clear from Fig~\ref{graph_properties2}, the values of the lower bounds are highly indicative for the absolute magnitude of the computed $\text{SLd}$, with the Grover coin producing substantially higher values. 

\begin{figure}
 \centering 
 \includegraphics[width= 0.8\columnwidth, angle=0]{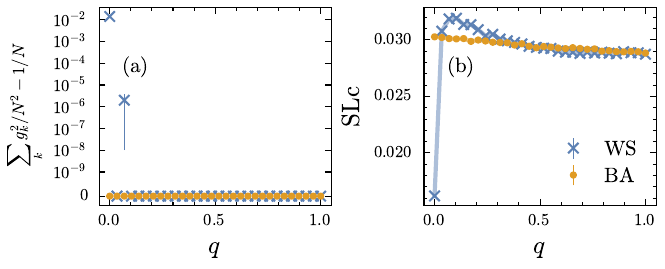} 
 \caption{Spectral properties of the Hamiltonian $H_q$ as a function of rewiring probability $q$. (a) Degeneracies in the spectrum of $H_q$. (b) Spectral localization of $H_q$.} 
 \label{spectrum_CTQW}%
\end{figure}

 Figure~\ref{spectrum_CTQW} shows spectral degeneracy and $\text{SLc}$ as a function of $q$ for the CTQW. With the exception of the highly symmetric WS network ($q=0$), spectral degeneracies are only occasionally observed, while no degeneracies are observed for BA networks. 
 
 Spectral localization follows different trends for the two network models under the rewiring procedure. For BA networks, $\text{SLc}$ decreases slightly with $q$. In contrast, WS networks show a trade-off between clustering and symmetry, as localization increases with clustering, but decreases rapidly with increasing network symmetry, leading to eigenvectors that are almost completely delocalized. Spectral localization of the Laplacian is increased due to degree heterogeneity and clustering. Normalizing the Laplacian greatly reduces the impact due to degree heterogeneity, while not significantly altering the effect of clustering~\citep{mcgraw_2008}, explaining the small difference in $\text{SLc}$ between BA and ER networks.

\subsection{Limiting degree distributions of DTQWs}
\label{Limiting Degree Distributions of DTQWs}

\begin{figure}
\centering
\includegraphics[width= 0.7\columnwidth, angle=0]{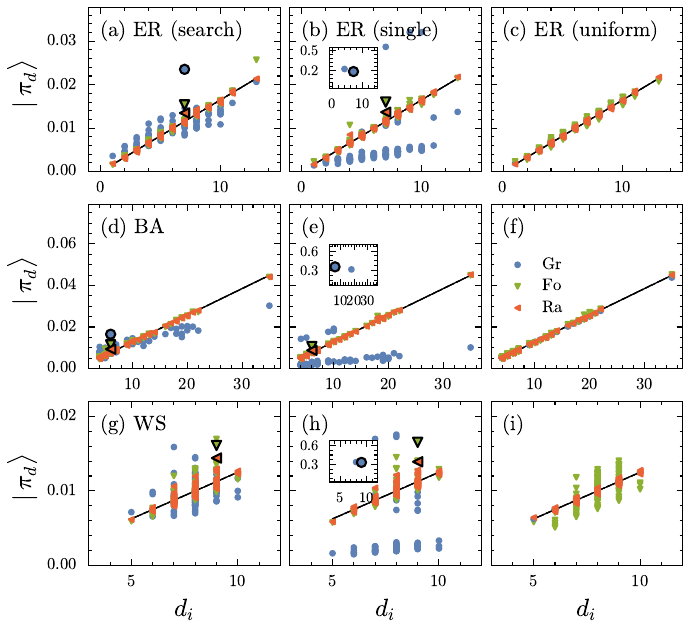} 
\caption{Node degree dependence of the limiting distributions $|\pi_d \rangle$ for DTQWs. We show results for three types of synthetic networks and nine (coin, initial condition) combinations with Grover (Gr), Fourier (Fo), and Haar-random (Ra) coins. Columns correspond to the search, single, and uniform initial condition, respectively. Rows correspond to ER, BA, and WS networks (rewiring probability $q = 0.05$). The black curve is the CRW reference. Enlarged symbols indicate the source node. The insets visualize the outliers for the Grover coin.}
\label{Limiting_distributions}%
\end{figure}

We start our analysis by comparing the limiting distributions $|{\pi_d} \rangle$ as a function of the node degree $d_i$ for the DTQW and CRW for the three network models (Fig.~\ref{Limiting_distributions}). Our primary observation is the large variation in $| \pi_d \rangle$ across the DTQWs, whereas the CRW’s ones systematically reflect the degree distributions. Nonetheless, the magnitude of $|\pi_d \rangle$ is generally strongly correlated with degree. Some tendencies are observed. The (Grover, single) remains highly localized in its initial node, as shown by the insets, while (Grover, uniform) produces degree distributions resembling those of the CRW. The non-degenerate coins produce distributions closely related to the CRW for the ER and BA networks, but deviate strongly for the WS network.

Deviations between DTQW and CRW for localized initial conditions are expected, as QWs, unlike CRWs, possess initial-state memory. As becomes obvious by inspecting the results for the starting nodes (enlarged symbols), DTQWs tend to localize the walker at the source node. For a uniform initial condition, the bias towards the source node disappears, and $|\pi_d \rangle$ resembles the $|\pi_r\rangle$ one.

Degree distributions for the CTQW on similar networks are shown in~\citep{faccin_2013}, where deviations from the CRW are determined by the quantumness given by Eq.~(\ref{quantumness_CTQW}).
The limiting distributions presented in this section correspond to a single network realization. In the forthcoming sections, we display results obtained after averaging over network realizations.

\subsection{Return probabilities}
\label{Return Probabilities}

During the network exploration process, QWs retain memory of their initial condition. The average return probability, that is, the probability of finding the walker at the initial node, averaged over all nodes is

\begin{equation}
\langle \pi \rangle_R = \frac{1}{N} \sum_{i = 1}^{N} \pi(i|i).
\end{equation}

Here, $\pi(j|i)$ denotes the probability of finding the walker at node $j$ given that it was initially localized at node $i$. For the CRW, one has $\langle \pi_r\rangle_R = \frac{1}{N}\sum_{i = 1} \langle i| \pi_r \rangle = \frac{1}{N}$. Let us denote $| \pi_q \rangle$ as the limiting distribution of a QW (either $| \pi_c \rangle$ or $| \pi_d \rangle$). For $\langle \pi_q \rangle_R < 1/N$, the QW, on average, avoids the source node with respect to the CRW. For $\langle \pi_q \rangle_R > 1/N$, the QW tends to localize at the source node. Return probabilities of CTQWs are computed using Eq.~(\ref{ld_c})

\begin{equation}
\begin{split}
\langle \pi_c \rangle_R = \frac{1}{N} \sum_{i = 1}^{N} \sum_k^{N_\lambda} |\langle i|\Pi_k|i \rangle|^2
\
\equiv \text{SLc},
\end{split}
\end{equation}
which is precisely the spectral localization of the evolution operator~\citep{mulken_2007}. Thus, the average return probability provides a direct physical interpretation of SL in terms of the tendency of the walker to remain at its source node. Since SL is bounded from below according to $\langle \pi_c\rangle_R \geq \frac{1}{N^2} \sum_k^{N\lambda} g_k^2\geq\langle \pi_r\rangle_R$, the average return probability of a CTQW cannot be smaller than the corresponding CRW one. Hence, a CTQW cannot, on average, be source node evading relative to the CRW. On the other hand, the average return probabilities of the DTQW for the single initial condition obtained using Eq.~(\ref{ld_d}) and averaging over all single initial conditions is

\begin{align}
&\langle \pi_d^\text{single} \rangle_{R} = \frac{1}{2m} \sum_{(i,l)
\in E’} \pi_d\Big(i | (i,l)\Big) \notag
\\
&= \frac{1}{2m} \sum_{(i,l)
\in E’} \sum_{j \in \Gamma_i} \sum_{k = 1}^{N_\lambda} |\langle i \to j | \Pi_k | i \to l \rangle|^2 
\label{rp_d_s}
\\
&=\text{SLd} + \frac{1}{2m} \sum_{(i,l)
\in E’} \sum_{j\neq l \in \Gamma_i} \sum_{k = 1} ^{N_\lambda} |\langle i \to j | \Pi_k | i \to l \rangle|^2,
\notag
\end{align}

\noindent with $\pi_d\Big(i|(i,l)\Big)$ the probability of finding the DTQW walker at node $i$ given that it was initialized at edge $(i,l)$. The second term arises due to transition probabilities between edges of the same node. The first term provides a lower bound $\langle \pi_d\rangle_R \geq \sum_k^{N_\lambda} g_k^2 /4m^2 \geq 1/2m$, which does not exclude DTQWs starting from the single initial condition to be source node evading. Average return probabilities starting from node $i$ and search initial condition $|\psi(0) \rangle = \sum_{j \in \Gamma_i}\frac{1}{\sqrt{d_i}} | i \to j \rangle $ is bounded from below by

\begin{align}
\label{rp_d_search}
& \langle \pi_d^\text{search} \rangle_R = \notag
\\
&\frac{1}{N} \sum_{i = 1}^{N} \sum_{j \in \Gamma_i} \sum_{k = 1}^{N_\lambda} \left( \left| \frac{1}{\sqrt{d_i}} \sum_{j’ \in \Gamma_i}\langle i \to j | \Pi_k | i \to j’\rangle \right| \right)^2 \notag
\\
&\geq\frac{1}{NN_\lambda} \sum_{i = 1}^{N} \sum_{j \in \Gamma_i} \frac{1} {d_i} \left( \left| \sum_{j’ \in \Gamma_i}\langle i \to j | \sum_{k = 1}^{N_\lambda} \Pi_k | i \to j’\rangle \right|\right) ^2  \notag
\\
&\geq \frac{1}{N_\lambda}.
\end{align}
Here, we have made use of $\sum_k\Pi_k = I$ and, in the presence of degeneracies, this is a weaker lower bound than obtained for the single initial condition.

\begin{figure}
\centering

\includegraphics[width=0.7\columnwidth, angle=0]{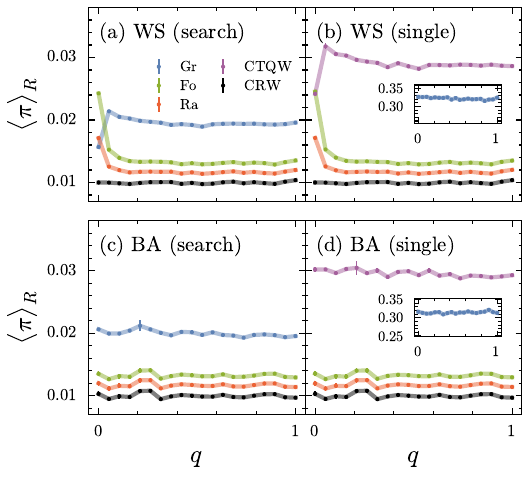} 
\caption{Return probability $\langle \pi \rangle_R$ a function of the rewiring probability $q$. Results are shown for the DTQW (Grover (Gr), Fourier (Fo), and Haar-random (Ra) coins), the CTQW and the CRW. Columns correspond to the search and single initial conditions. (a,b) Networks starting from WS. (c,d) Networks starting from BA. The source nodes are sampled randomly.}
\label{return_degree}%
\end{figure}

As seen in Fig.~\ref{return_degree}, all considered flavors of the QW tend to return to the source node. For the DTQWs, it is observed that $\langle \pi_d^\text{single} \rangle_R$ is related to $\text{SLd}$, as suggested through Eq.~(\ref{rp_d_s}). Of interest are the high values of $\langle \pi_d^\text{single} \rangle_R$ for the Grover coin (Fig.~\ref{return_degree}(b,d)) which arises from the highly degenerate spectrum and the lower bound Eq.~(\ref{rp_d_s}). This is greatly reduced for $\langle \pi_d^\text{search} \rangle_R$, as it appears that $\text{SLd}$ does no longer provide a lower bound. For the CTQW, one has $\langle \pi_c \rangle _R = \text{SLc}$. 

\subsection{Localization of the limiting distributions}
\label{Localization of the Limiting Distributions}

\begin{figure*}
\centering
\includegraphics[width=0.8\textwidth, angle=0]{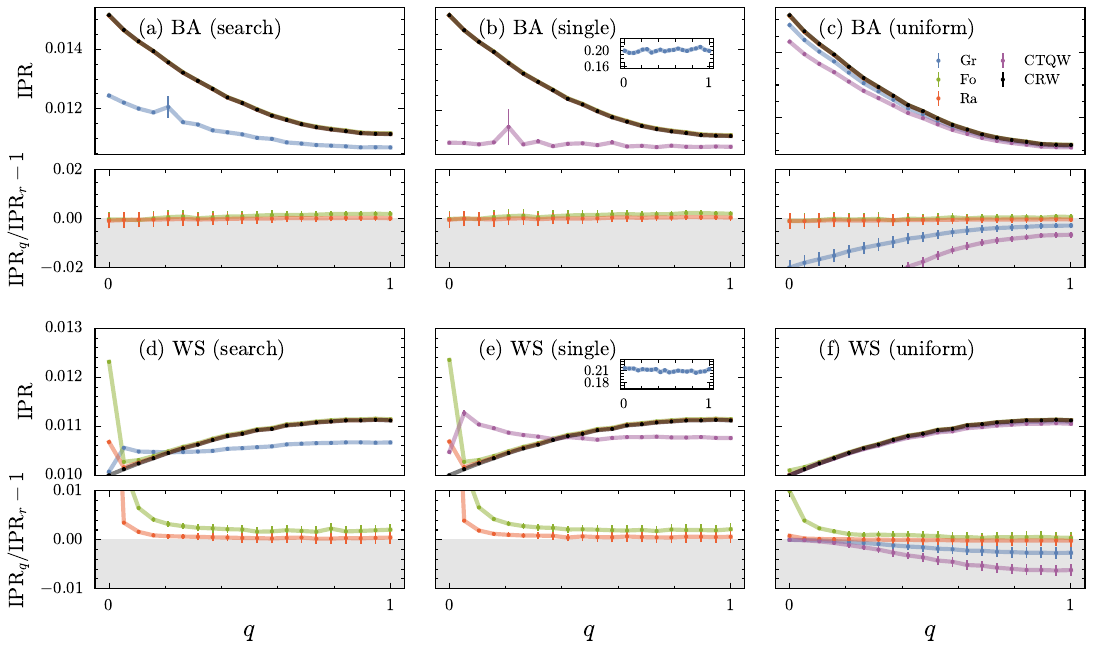} 
\caption{Localization of the limiting distributions as a function of rewiring probability $q$. (a-c) Networks starting from a BA one. (d-f) Networks starting from a WS one. Results are shown for the DTQW (Grover (Gr), Fourier (Fo), and Haar-random (Ra) coins), the CTQW and the CRW. Columns correspond to the search, single, and uniform initial conditions, respectively. First and third row: the $\text{IPR}$ of the limiting distributions as a function of the rewiring probability $q$. Second and fourth row: ratio of the IPR of QW ($\text{IPR}_q$) and of CRW ($\text{IPR}_r$). Ratios of Grover coin and CTQW with localized initial conditions are omitted because they lie outside the plotted ranges. A source node is sampled randomly for localized initial conditions.}
\label{degree_IPR}%
\end{figure*}

We investigate whether the QWs explore the full network or rather explore only a subset of the available nodes, by considering $\text{IPR}(\pi_q)$. Fig.~\ref{degree_IPR} shows that for the BA model, non-degenerate DTQWs exhibit localization similar to CRW for all initial conditions. Specifically, localization scales with degree heterogeneity. Relative to the CRW, the (Grover, search) and (Grover, uniform) spread more evenly over the network, although their localization roughly follows the degree heterogeneity. In contrast, (Grover, single) localizes on a handful of nodes. The localization of (CTQW, uniform) closely resembles the CRW one. This accordance improves with decreasing degree heterogeneity, as suggested by Eq.~(\ref{quantumness_CTQW}). The same scaling is observed for the Grover walk.

Figure~\ref{degree_IPR}(d-f) shows that network clustering correlates with localization of the limiting distribution starting from a localized initial state. For the (CTQW, single), increasing clustering can enhance localization~\citep{bottcher_2025}. In the absence of spectral degeneracies, this localization is directly related to localization properties of the eigenvectors of the normalized Laplacian~\citep{mcgraw_2008}. Localization of non-degenerate DTQWs follows the CRW result, but deviations are present and scale with $\text{SLd}$. The case of (Grover, search) is more complex. As degree heterogeneity decreases, localization initially decreases. Beyond a certain point, localization increases with increasing clustering, exhibiting behavior similar to that of (CTQW, single).

To obtain a deeper understanding of the results shown in Fig.~\ref{degree_IPR}, we define the source-averaged $\mathrm{IPR}(\pi_c)$ as

\begin{equation}
\begin{split}
\langle\text{IPR}(\pi_c) \rangle = \frac{1}{N} \sum_{s = 1}^{N} \text{IPR}(\pi_c(|\psi_0 \rangle = |s
\rangle))
\\
= \frac{1}{N} \sum_{s = 1}^{N} \sum_{i = 1}^{N} \left( \sum_{k = 1}^{N_\lambda} |\langle i| \Pi_k |s \rangle|^2 \right)^2,
\end{split}
\end{equation}
which quantifies the mean localization of CTQWs starting from a localized state for a given network. When averaging over different network realizations, this quantity is equal to $\text{IPR}(\pi_c)$ starting from a randomly selected node, averaged over different initial conditions. By discarding the off-diagonal terms, which are strictly non-negative since $|\langle i| \Pi_k |s \rangle|^2 \geq 0$, and by applying the Jensen's inequality, one obtains a lower bound
\begin{equation}
\begin{aligned}
\langle \text{IPR}(\pi_c)\rangle &\geq \frac{1}{N} \sum_{s = 1}^{N} \left( \sum_{k = 1}^{N_\lambda} |\langle s| \Pi_k |s \rangle|^2 \right)^2
\\
&\geq \left(\frac{1}{N} \sum_{s = 1}^{N} \sum_{k = 1}^{N_\lambda} |\langle s| \Pi_k |s \rangle|^2 \right)^2
\\
&= (\text{SLc})^2.
\end{aligned}
\label{lower bound}
\end{equation}

\noindent This is equal to $\langle\pi_c \rangle _R^2$. Since the IPR of any distribution is lower bounded by $1/N$, $\text{SL} > \frac{1}{\sqrt{N}}$ for the previously lower bound not to be trivial. In similar fashion, we define the $\text{IPR}(\pi_d)$ averaged over all source edges by

\begin{equation}
\begin{aligned}
&\langle \text{IPR} (\pi_d^\text{single}) \rangle = \frac{1}{2m} \sum_{(r,s) \in E’} \text{IPR}(\pi_d(|\psi_0 \rangle = | r \to s \rangle))
\\
&= \frac{1}{2m} \sum_{(r,s) \in E’} \sum_{i = 1}^{N} \left( \sum_{j \in \Gamma_i} \sum_k |\langle i \to j| \Pi_k | r \to s \rangle|^2 \right)^2 \; .
\end{aligned}
\end{equation}

By only considering the $r = i$ and $s = j$ contributions, neglecting all other terms since $|\langle i \to j| \Pi_k | r \to s \rangle|^2 \geq 0$ and applying Jensen's inequality, one obtains

\begin{equation}
\begin{aligned}
&\langle \text{IPR} (\pi_d^\text{single}) \rangle 
\\
&\geq \frac{1}{2m} \sum_{(r,s) \in E’} \left( \sum_{k = 1} |\langle r \to s| \Pi_k | r \to s \rangle|^2 \right)^2
\\
&\geq \left( \frac{1}{2m} \sum_{(r,s) \in E’} \sum_{k = 1} |\langle r \to s| \Pi_k | r \to s \rangle|^2 \right)^2
\\
&= (\text{SLd})^2.
\end{aligned}
\label{lower bound2}
\end{equation}

Thus, for both CTQWs and DTQWs, $(\text{SL})^2$ provides a lower bound on $\langle \text{IPR} \rangle$. The interpretation of this result is as follows: the source averaged IPR of the limiting distribution is lower bounded by the square of the average probability to return to the node/edge from which the QW has started. To understand the role of the neglected terms in Eqs.~(\ref{lower bound}) and~(\ref{lower bound2}), consider delocalized eigenvectors, where $|\langle i | \lambda_k \rangle|^2 \approx 1/N$. In this case, the neglected term in the CTQW can be approximated by

\begin{equation}
\begin{split}
\frac{1}{N}\sum_{s=1}^{N} \sum_{i \neq s}^{N} \left( \sum_{k = 1}^N |\langle i | \lambda_k \rangle\langle \lambda_k |s \rangle|^2 \right)^2
\\
\approx \frac{1}{N} \sum_{s = 1}^{N} \sum_{i \neq s}^{N} \left( \sum_{k = 1}^N \frac{1}{N} \frac{1}{N}\right)^2 = \frac{N-1}{N^2}
\end{split}
\end{equation}

which is of the order of the trivial lower bound of the IPR. Hence, even for eigenvectors that are not strongly localized, they can determine the scaling behavior of the source averaged $\mathrm{IPR}(\pi_c)$. The results in Fig.~\ref{return_degree}(d,e) are consistent with this interpretation. 

For non-degenerate DTQW and low $\text{SLd}$, one has $|\pi_d \rangle \approx |\pi_r \rangle$ (Eq.~(\ref{pi_d_del})). Therefore, localization of $| \pi_d \rangle $ becomes reflective of the degree heterogeneity. For CTQW and DTQW with the Grover coin, the latter is not the case, as deviation from the CRW is not determined by $\text{SL}$.

\section{Community Detection with Quantum Walks}
\label{community detection}

\begin{figure*}
 \centering 
 \includegraphics[width=\textwidth, angle=0]{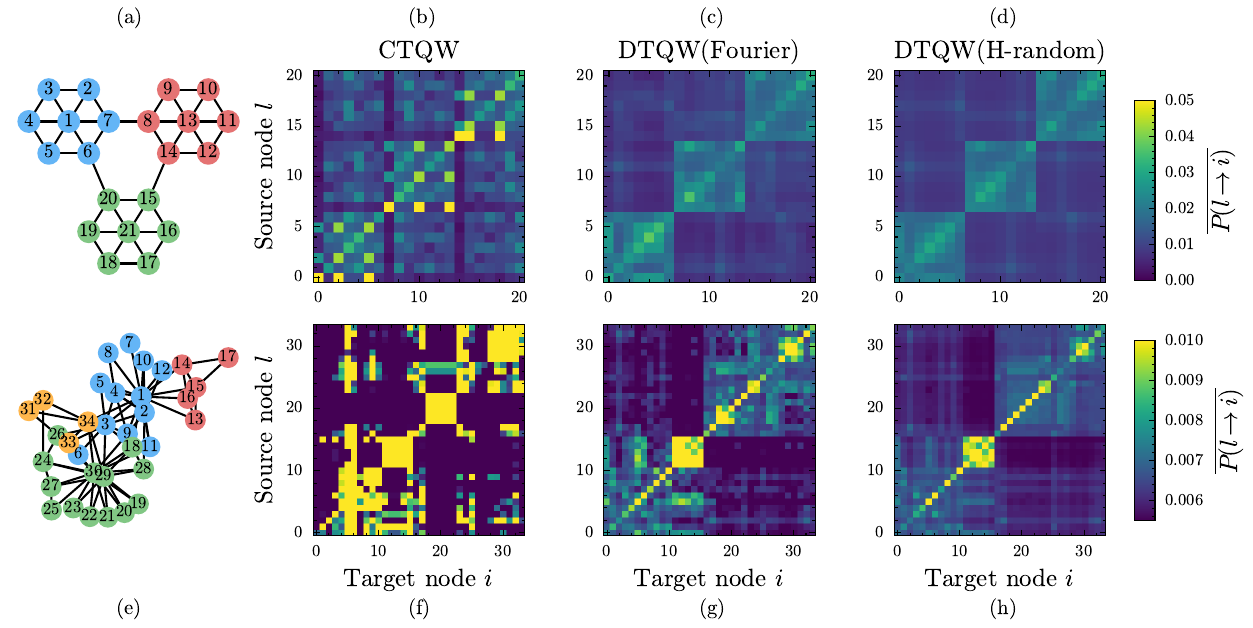} 

 \caption{Limiting transition rates $\overline{P(i \to j)}$ as computed with a QW algorithm. (a) Synthetic community network with $N = 21$ and three distinct communities. (e) Karate club network~\citep{zachary_1997} with $N = 34$. (b,f) $\overline{P_c(i \to j)}$ from CTQW. (c,g) $\overline{P_d(i \to j)}$ from the DTQW with the Fourier coin. (d-h) $\overline{P_{N_r}(i \to j)}$ from the DTQW using the Haar-random coin ($N_r = 100$). Node colors correspond to the detected communities.}
 \label{example graph}
\end{figure*}

In this section, we consider community detection as a case study for exploring the potential of quantum walks to infer network properties. Network community detection aims to identify groups of nodes that are more densely connected with each other than with nodes belonging to other groups. A community detection method can be constructed from the observation that densely connected nodes can ``trap" random walkers~\cite{mukai_2020}. For the CRW, this method is ineffective as the limiting distribution reflects the node's degree without capturing other structural properties. A community detection algorithm that is based on the CRW is Walktrap~\citep{pons_2006}. It evolves the CRW for a limited number of time steps to make sure that it captures other structural information beyond the degree. In~\cite{mukai_2020} it was shown that the limiting distribution of the Fourier DTQW does reveal the community structure. The method is based on determining the normalized limiting degree transition rate $\overline{P(i \rightarrow j)}$. The underlying assumption is that walkers have a high probability of transitioning between intracomummity node pairs and lower probability for intercommunity node pairs. As such, $\overline{P(i \rightarrow j)}$ reveals the community structure. In~\cite{mukai_2020}, one constructs $\overline{P_d(i \rightarrow j)}$ with the DTQW using (Fourier/Grover, single) and averaging over all edges of the source node

\begin{equation}
\label{P_d}
\overline{P_d(i \rightarrow j)}
=
\frac{1}{d_i d_j}
\sum_{l \in \Gamma_i}
\pi_d\left(j | (i,l) \right),
\end{equation}

\noindent with $(i,l)$ the walk's initial edge. The authors mentioned that $\overline{P_d(i \rightarrow j)}$ of the Fourier coin is dependent on node labeling. In this work, we also consider the DTQW with the Haar-random coin. Since the probability amplitudes assigned to the edges depend on the particular realization of the coin, we average over independent coin realizations to compensate for its stochastic nature 

\begin{equation}
\label{P_r}
\overline{P_{N_r}(i \rightarrow j)}
=
\frac{1}{d_i d_j N_r}
\sum_{l \in \Gamma_i}
\sum_{a = 1}^{N_r}
\pi_q\left(j| (i,l), C_a \right),
\end{equation}

\noindent where $N_r$ is the number of independent coin realizations and $C_a$ denotes a particular coin realization. For sufficiently large $N_r$, the $\overline{P_{N_r}(i \rightarrow j)}$ is node label invariant, as on average the Haar-random coins do not bias the edges. For the CTQW, we similarly construct

\begin{equation}
\label{P_c}
\overline{P_c(i \rightarrow j)}
=
\frac{1}{d_j}
\pi_c\left(j | i \right),
\end{equation}
with $i$ the initial node of the walker.

We consider two networks: a synthetic network consisting of three communities (Fig.~\ref{example graph}(a)) and the Zachary karate club network ~\citep{zachary_1997} (Fig.~\ref{example graph} (e)). The (Grover, single) combination is not considered as it localizes at the initial node~\citep{mukai_2020}. For the three-community network of Fig.~\ref{example graph}(a), the CTQW does not remain trapped in the source node's community but diffuses throughout the network, except for nodes 1, 13, and 21. This corraborates with recent observations that CTQW can occasionally localize in nodes with high local clustering~\citep{bottcher_2025}. On the other hand, the Fourier and the Haar-random coins clearly reveal the three-community structure of this network. The last one gives rise to more uniformly intracommunity transition probabilities. The results for the Karate club are in line with those findings. The CTQW does not detect the community structure, but either localizes on single or small node structures, or diffuses throughout most of the network. With the Fourier coin, the DTQW is able to separate the network into two communities. The Haar-random coin reveals the same mesoscopic structure as the Fourier coin, while producing more uniform intracommunity transition probabilities. We have tested the convergence of $\overline{P_{N_r}}$, both as a function of $N_r$, and across independent estimates of $\overline{P}^{i}_{N_r}$ for a given $N_r$ (not shown here). Both tests show the expected decrease in variation with increasing $N_r$. 

The results of this section suggest that the community detection potential of the DTQW is not a property exclusively linked to the Fourier coin. The Haar-random coin exhibits a comparable ability to identify the mesoscopic structure of the network, while additionally producing more uniform intracommunity distributions.

\section{Conclusion}
\label{Conclusion}

Quantum Walks (QWs) are increasingly being used for network analysis as an alternative to classical walks. While QWs interact with the network structure beyond degree, it remains to be determined under which circumstances they offer advantages and opportunities for network explorations that are not provided by CRWs. Additionally, QWs come in many flavors, with choices for the initial conditions and evolution operators. To clarify the impact of these choices on network analysis, we presented a comparative analysis of various QW flavors. To this end, we compared their long-time mean probability distributions across a broad range of synthetic networks. This approach is motivated by the fact that interference terms of QWs tend to cancel out under time-averaging, such that the QWs can be understood from the spectral decomposition alone. We have shown that node degree is a driving mechanism for the limiting distributions of QWs. Nevertheless, a diversity induced by the evolution operator and initial conditions is observed.

Although it remains challenging to draw systematic conclusions from these studies, spectral localization offers a single unifying framework that provides a quantitative and qualitative insights into the global behavior of QW flavors on complex networks. In particular, we demonstrated that spectral localization provide lower bounds for both average return probabilities and localization.

As a prototypical example of network analysis using QWs, we have addressed community detection. We found that the Haar-random coin enhances the ability to uniformly identify intra- and intercommunity transition distributions, while also overcoming the issue of arbitrary node labeling.

Our analysis supports exploring the Haar-random coin on complex networks next to the Fourier coin. Despite its randomness, the resulting long-time mean distributions closely resemble those obtained with the Fourier coin. This can be attributed to the fact that the entries of the Fourier coin depend on the ordering of the nodes. However, when the ordering is arbitrary, as is typical for complex networks, the Fourier coin loses part of its structure and effectively acts as a coin with random phases, but preserving equal coupling strengths across all edges. 

The present analysis, which is primarily based on small synthetic networks with strong clustering or high degree heterogeneity, provides directions for future work. Real-world networks can display additional structural features beyond clustering and degree heterogeneity, and range over multiple orders of magnitude in size. Furthermore, we focused here on long-time mean distributions. Understanding how QWs evolve on complex networks remains an important direction for future research. While the relationship between network statistics and the dynamics of a walker on a network in CTQWs can be explored through spectral decomposition \citep{mcgraw_2008, hata_2017}, an equivalent framework for DTQWs remains largely unexplored.
\section{Acknowledgments}

We thank Lucas B{\"o}ttcher for the helpful comments and discussions. J.V and J.R. are partially supported by the Belgian Special Research Fund (BOF) (2024/01/018). L.E.C.R. was partially supported by the Belgian Special Research Fund (BOF) (2024/01/709).

\bibliography{citations}

\end{document}